# Electronic evidence for intrinsic topological pairing in spin-triplet superconductor $K_2Cr_3As_3$

**Authors:** Chao Yan[1]*, Xiao-Yu Yan[1]*, Jing Li[2]*, Zhongyi Zhang[3]*, Wen Huang[4]*, Hanbin Deng[1]*, Shams Sohel Islam[5], Xingzhe Wang[6], Nan Xu[6], Hong Ding[7], Ming Shi[2], Francesco Petocchi[8,9], Philipp Werner[8], Mu-Wei Gao[1], Wei Song[1], Guowei Liu[10], Hailang Qin[10], Rui Zhou[11], Changming Yue[1], Shuoying Yang[1], Yue Zhao[1], Desheng Wu[10], Jia Yu[10], Toni Shiroka[5], Zurab Guguchia[5]†, Xianxin Wu[12]†, Guanghan Cao[2], Qi-Kun Xue[1,10], Jia-Xin Yin[1,10]†

**Affiliations:**

[1]Department of Physics, State key laboratory of quantum functional materials, and Guangdong Basic Research Center of Excellence for Quantum Science, Southern University of Science and Technology, Shenzhen 518055, China.

[2]School of Physics, Zhejiang University, Hangzhou, China.

[3]Department of Physics, Hong Kong University of Science and Technology, Clear Water Bay, Hong Kong, China.

[4]School of Physical Sciences, Great Bay University, Dongguan 523000, China.

[5]Laboratory for Muon Spin Spectroscopy, Paul Scherrer Institute, CH-5232, Villigen PSI, Switzerland.

[6]Institute for Advanced Studies, Wuhan University, Wuhan 430072, China.

[7]Tsung-Dao Lee Institute & School of Physics and Astronomy, Shanghai Jiao Tong University, Shanghai, China.

[8]Department of Physics, University of Fribourg, 1700 Fribourg, Switzerland.

[9]Department of Quantum Matter Physics, University of Geneva, 24 Quai Ernest-Ansermet, 1211 Geneva 4, Switzerland.

[10]Quantum Science Center of Guangdong-Hong Kong-Macao Greater Bay Area (Guangdong), Shenzhen, China.

[11]Institute of Physics, Chinese Academy of Sciences, and Beijing National Laboratory for Condensed Matter Physics, Beijing 100190, China.

[12]CAS Key Laboratory of Theoretical Physics, Institute of Theoretical Physics, Chinese Academy of Sciences, Beijing 100190, China.

*These authors contributed equally. †Corresponding authors. E-mail: zurab.guguchia@psi.ch; xxwu@itp.ac.cn; yinjx@sustech.edu.cn

**Achieving intrinsic topological superconductivity is a fundamental challenge. The spin-triplet superconductor $K_2Cr_3As_3$ has been proposed to realize intrinsic topological pairing hosting Majorana zero mode (MZM), while direct evidence remains elusive owing to difficulties in probing this material featuring a tiny crystal size. Here we provide high-resolution electronic evidence for its intrinsic topological pairing using dilution-refrigerator-based scanning tunneling microscopy combined with advanced nano-cleavage technology. We realize its atomically flat surface and observe a sharp full pairing gap, emerging from correlated quasi-1D electronic states. Upon applying a magnetic field, the superconducting coherence peak energy anomalously increases, in contrast to vacuum tunneling data observed in most other type-II superconductors. Within the vortex cores, we detect a non-splitting zero-energy bound state accompanied by a sequence of half-integer-shifted Caroli de Gennes Matricon (CdGM) states, the fraction of vortices hosting zero-mode decreases with increasing fields, and the zero-energy core states exhibit spin polarization when probed with a magnetic tip, all supporting the existence of MZM. The distinct magnetic-field response and excitation are consistent with proposed intrinsic topological pairing in the dominant quasi-1D electrons, effectively realizing Kitaev chains in quantum materials.**

Magnetism and superconductivity often manifest as antagonistic phases of matter, yet they are intricately intertwined in several families of unconventional superconductors, including heavy-fermion compounds, cuprates, and iron-based superconductors [1]. Understanding the nature of electron pairing in strongly correlated superconductors remains at the forefront of research. Progress in this field promises to elucidate pathways toward higher-temperature superconductivity and intrinsic topological pairing, potentially enabling next-generation quantum technologies. Soon after the discovery of pressure-induced superconductivity in the magnetic compound CrAs [2,3], superconductivity with a critical transition temperature of $T_c$ = 6.1 K was reported in the quasi-1D material $K_2Cr_3As_3$ under ambient pressure [4]. As Cr ions typically exhibit magnetism, and the quantum fluctuations are substantially enhanced in quasi-1D systems, the discovery of superconductivity in this material was unexpected. It possesses a quasi-1D crystal structure comprising infinite linear CrAs chains, with the inner Cr chain consisting of geometrically triangular complexes (Fig. 1(a)). Historically, the first reported ferromagnetic superconductor also hosts a geometrically frustrated lattice [5,6], initiating discussions on spin-triplet superconductivity in quantum materials. Notably, accumulating experimental evidence [7–17] and theoretical analyses [18–20] strongly support the presence of spin-triplet pairing in $K_2Cr_3As_3$, which has a topologically trivial quasi-1D band structure. Because certain triplet pairings in a quasi-1D system are topological, $K_2Cr_3As_3$ emerges as a promising candidate for realizing intrinsic topological superconductivity hosting MZM, which requires direct electronic evidence.

Although single crystal of $K_2Cr_3As_3$ has been available for a decade, the electronic characterization of its superconducting state has remained elusive due to persistent experimental challenges. The single crystals are air-sensitive and hair-thin, with a typical width of ~100μm (Fig. 1(b)), which makes cleavage extremely challenging. As a result, no reports of topographic data from scanning tunneling microscopy (STM) and not even to mention spectroscopy. With recent advances in microscopy technologies designed for 2D materials, researchers have gained greater confidence in handling air-sensitive and microscale samples, although the cleavage of such microscale samples remains unprecedented. We have leveraged these technological advancements, combining them with our prior experience in cleaving other crystals with geometrically frustrated lattices [21], and developed a meticulous procedure (Fig. 1(c)) that enables the preparation of atomically flat cleavage surfaces. Subsequently, we conducted systematic, state-of-the-art characterizations of the superconducting properties using dilution-refrigerator-based STM under strong magnetic fields. Unless otherwise specified, the lattice temperature during our measurements was maintained at 30 mK, and the electronic temperature was estimated to be 90 mK by fitting the *s*-wave superconducting gap [22]. Our STM data is further supported by angle-resolved photoemission spectroscopy (ARPES), muon spin resonance (μSR), and theoretical calculations.

Figure 1(d) shows the topographic image of an atomically flat cleaved crystal surface. It exhibits stripe-like features, with an inter-stripe spacing consistent with the CrAs chains. The quasi-1D chain atomic lattice structures imply quasi-1D electronic structures in the momentum space, which we explore with angle-resolved photoemission spectroscopy (ARPES). Our ARPES measurement of the Fermiology also confirms the dominance of the quasi-1D Fermi surface [23–26] (Fig. 1(e)), supported by our extended DMFT calculations [23–27] showing that the spectral weight of the 3D Fermi surface is suppressed by electron correlation effects ( see Supplemental Material [28]). Over a wide energy range of ±200 meV, we detect linearly suppressed tunneling states near the Fermi level (Fig. 1(f)). This observation aligns with the pioneering ARPES data [38], and has been interpreted as Tomonaga-Luttinger liquid behavior [38–41] for interacting quasi-1D electrons. The identification of the dominant interacting quasi-1D electronic structure is crucial for the formation of the dominant triplet pairing without mixing with singlet pairing. Although 3D noncentrosymmetric superconductors generally exhibit a mixture of spin-triplet and spin-singlet pairings, the mixing in $K_2Cr_3As_3$ can be rather weak due to its quasi-1D structure. In particular, in the pure 1D limit, the mirror plane perpendicular to the CrAs chain fully decouples the triplet and singlet pairings. Therefore, it is highly desirable to characterize the superconducting electronic structure of this nearly pure triplet superconductivity.

The lower-energy spectrum between ±12 meV, measured with higher energy resolution, reveals a tiny energy gap at the Fermi level, as well as a bump at 3.8 meV, likely representing a band-edge feature (inset of Fig. 1(f)). With the highest energy-resolution setup, we observe a sharp pairing gap with pronounced coherence peaks, which disappear above the bulk $T_c$ (Fig. 1(g)). We also identify regions likely covered by K atoms, in which the atomic lattice structure is not clearly resolved (Fig. S2 in Supplemental Material [28]). Nevertheless, the superconducting gap measured across the K-covered surface is similar and spatially homogeneous (Fig. 1(h)), suggesting that surface K atoms have minimal influence on the observed electron pairing. We note that the pairing gap in $K_2Cr_3As_3$ is extraordinarily sharp, providing an excellent platform for investigating the spectroscopic characteristics of intrinsic topological superconductivity.

The full pairing gap is further confirmed by bulk-sensitive muon spin resonance (μSR) measurement [42] (Fig. 1(i)). A key microscopic property of the superconducting state that can be directly probed by transverse-field μSR is the superfluid density, which is obtained from the second moment of the field distribution, extracted through the muon spin depolarization rate $\sigma$, which relates to the magnetic penetration depth $\lambda$ as $<(\Delta B)^2> \propto \sigma^2 \propto \lambda^{-4}$. Since $\lambda^{-2}$ is proportional to the superfluid density, $\sigma$ provides a direct measure of this quantity. We perform transverse-field μSR experiments at 50 mT down to 400 mK to obtain the relaxation rate $\sigma$ that is proportional to superfluid density. $\sigma$ suddenly rises below a critical temperature matching the middle point of the diamagnetic transition (Fig. 1(b)). Crucially, $\sigma$ reaches its zero-temperature value exponentially, consistent with the nodeless gap pairing. The small value of $\sigma$ indicates a very low superfluid density, whose ratio with $T_c$ is similar to that reported for strongly correlated cuprates. We further employ the zero-field μSR experiment, which is sensitive to tiny magnetic fields. We find no systematic change of internal field width $\Gamma$ across $T_c$. The random fluctuations of $\Gamma$ are less than $\pm 2.5$ $ms^{-1}$, and time-reversal symmetry-breaking signal [22,43] in $Sr_2RuO_4$ or kagome superconductors is typically of 30 $ms^{-1}$ for comparison. Thus, our high-accuracy μSR data further uncover that the nodeless pairing preserves time-reversal symmetry.

We further perturb the system by applying a magnetic field perpendicular to the surface in our STM. With increasing magnetic field, vortices progressively emerge, as evidenced by the zero-energy differential conductance maps (Fig. 2(a)). Fourier-transform analysis in reciprocal space and autocorrelation analysis in real space (Fig. 2(b)) both indicate that the vortices form a distorted quasi-hexagonal lattice. This distortion likely originates from anisotropy in the penetration depth or effective mass intrinsic to the quasi-1D system. The vortex density increases linearly with the field strength, and analysis of this rate reveals that each vortex carries a quantized flux of $h/2e$ (Fig. 2(c)). Measurements of the superconducting gap between vortices reveal systematic changes. The elevation of the gap bottom can be attributed to leakage from the vortex-core states as seen in other type-II superconductors under magnetic fields. Remarkably, the coherence peak progressively shifts to higher binding energies as the magnetic field increases (Fig. 2(d)).

To the best of our knowledge, existing scanning tunneling microscopic studies on other type-II superconductors have not reported such a notable enhancement of the coherence-peak energy under a magnetic field. We extract and plot the normalized coherence-peak energy $E_P/E_{P0}$ (where $E_{P0}$ is the coherence peak energy at zero-field) as a function of the normalized magnetic field $H/H_{c2}$ (where $H_{c2}$ is the upper critical field) in Fig. 2(e) to more clearly demonstrate its enhancement with applied magnetic field. Some examples are summarized in Fig. 2(e) for comparison [22,44–52]. Although the orbital and magnetic pair-breaking suppress the superconducting order parameter, the Zeeman splitting [53] and the screening-supercurrent-induced Doppler shift [54] increase the coherence-peak energy. These two types of effects compete, and the former prevails in most other type-II superconductors. The anomalous enhancement of the coherence-peak energy observed here thus supports the relatively weak magnetic pair-breaking effect. This behavior contrasts with the data for most other type-II superconductors and is consistent with the widely discussed spin-triplet pairing in this system from an electronic-spectroscopy perspective. However, it cannot serve as a direct proof of triplet pairing, and we further explore the vortex-core-state spectra to gain additional insight into the topological aspect of the pairing.

Spectroscopic imaging of a single vortex at 1 T is presented in the inset of Fig. 3(a). Fitting the spectroscopic data to an exponential-decay function yields superconducting coherence lengths along and perpendicular to the CrAs chain of $\xi_c$ = 35 Å and $\xi_{ab}$ = 28 Å, respectively, consistent with previous estimates from transport measurements [9,14]. At the vortex-core center, we detect a distinct zero-bias peak accompanied by additional side peaks (Fig. 3(b)). We systematically measure the differential conductance along two high-symmetry lines passing through the vortex-core center, as well as their diagonal directions (Fig. 3(c)), and find that the zero-bias peak remains notably robust. No detectable splitting of the zero-bias peak is observed; however, its intensity progressively diminished with increasing distance from the core center. Our thorough measurements along different directions are crucial, as it has recently been reported that a trivial vortex-core state can also appear unsplit in one direction, yet split in others [55]. We also measured the tunneling spectra at the same atomic location under zero field, confirming that the robust zero-energy state is bound to the magnetic flux (Fig. 3(d)).

The vortex core in a superconductor can host CdGM states [56] with energies $E_n = (n - \frac{1}{2})\frac{\Delta^2}{E_F}$, (n = 1, 2, 3… is the planar angular momentum quantum number, $\Delta$ is the pairing gap and $E_F$ is the Fermi energy) and the wave functions of higher order states distribute progressively away from the vortex core. In conventional superconductors in the classical limit $\Delta << E_F$, these states are often indistinguishable in experiments. There can be a broad zero-bias peak signal at the core center that progressively splits when measured away from the center [57], resulting in an X shape [58,59], which is distinct from our observations. This contrast suggests the possibility of a symmetry-protected MZM, and indicates that the system is in the quantum limit [56–61] with $\Delta$ of the same order as $E_F$. When such a MZM coexists with CdGM states in the quantum limit, the CdGM states can exhibit a half-integer level shift and become: $E_n^* = n\frac{\Delta^2}{E_F}$. A careful inspection of our data on the side peaks reveals their energy positions approximately at $E_{n=1,2,3}^* = n\frac{\Delta^2}{E_F} \approx \pm 0.2\ meV, \pm 0.4\ meV, \pm 0.6\ meV$ (left panel in Fig. 3(f)), which suggests that in a trivial vortex core without a zero mode, we should detect CdGM states near $E_{n=1,2,3} = \left(n - \frac{1}{2}\right)\frac{\Delta^2}{E_F} \approx \pm 0.1\ meV, \pm 0.3\ meV, \pm 0.5\ meV$. Experimentally, we have indeed detected such trivial vortex-core states with pairs of peaks near ±0.1 meV, ±0.3 meV and ±0.5 meV (Fig. 3(e) and middle panel in Fig. 3(f)). The extracted CdGM states in nontrivial and trivial vortex cores are compared in the right panel of Fig. 3(f), which demonstrates the half-integer-level shift to provide deeper insight into the topological nature of the MZM [62].

Detection of these discrete energy levels benefits from our high-resolution measurements at ultra-low temperature. If we take $\Delta$ = 0.867 meV from the pairing-gap data and $\frac{\Delta^2}{E_F}$ = 0.2 meV from the CdGM states in $E_n^*$ and $E_n$, we estimate $E_F$ = 3.8 meV, which is consistent with the spectroscopic bump detected at 3.8 meV (inset in Fig. 1(f)) and with nearest band edge 10±23meV of the ARPES data fitted with first-principles calculations. This small Fermi energy is further consistent with a transport anomaly at 44 K [63] (correspond to a thermal energy of 3.81meV), and the unconventional feature in the Uemura plot (see Supplemental Material [28]). We also note that the observed side peaks are often not perfectly symmetric with respect to zero energy (not topologically protected), resembling the high-resolution vortex-core data in Fe(Te,Se) [64], that the origin of this asymmetry is likely related to electronic correlations and remains an open question.

The zero-energy bound state was repeatedly observed at the vortex cores under various magnetic fields (Fig. 3(g)). At these magnetic fields, the observed zero-energy bound state repeatedly exhibits unsplit behavior (Fig. S6 in Supplemental Material [28]). As the system exhibits both nontrivial and trivial vortex-core states, we conducted extensive investigations to obtain additional statistical insights. If these zero modes are of Majorana origin, their hybridization, enhanced by vortex positional disorder, can decrease the zero-bias peak fraction with increasing magnetic fields [64–67], although this effect alone does not sufficiently justify their Majorana nature. We measure core states under various magnetic fields, and find that the fraction of vortices exhibiting zero-energy modes (Table 1 in Supplemental Material [28]) progressively decreases with increasing fields (Fig. 3(h)), serving as complementary evidence for the MZM.

Lastly, the MZM are expected to exhibit spin polarization [60,68,69]. To examine this feature, we use an antiferromagnetic tip Cr, where the tip spin is robust against external fields within ±1.5 T as calibrated on a standard magnetic sample $Fe_{1+x}Te$ (Fig. S7 in Supplemental Material [28]) [70]. We measure zero-energy maps at ±1 T for the same area (Fig. 3(i)). We find that the vortex cores are not at the same location for reversed fields, thus a statistical analysis is necessary to examine the spin polarization of MZM. We find that zero-energy vortex-core states generally have stronger intensities at -1 T, and we compare 11 pairs of nearby zero-energy core states in Fig. 3(j) to demonstrate the statistical spin polarization. Their averaged intensity difference is 14%, on the same order as the detected spin polarization of MZM in other systems [60,68,69], and is in strong contrast with the absence of spin polarization in trivial zero-energy vortex core states [60] in $NbSe_2$. We also performed comparison measurements with a nonmagnetic tip for our system, showing that this difference is substantially reduced to 0.7% within the error bar for the intensity measurement. Therefore, our reversing-field measurements with controlled magnetic and nonmagnetic tips confirm the expected spin polarization of the MZM.

The non-splitting zero-energy bound states in different directions and under various fields, the half-integer-level shift of a sequence of CdGM states, the reduction in the fraction of the nontrivial vortices at higher fields, and finite spin polarization of the zero-energy core states together provide a coherent chain of evidence for MZM excitations in this superconductor. In previous experiments, the MZM within a vortex core [58,59,61,64,71–74] has been predominantly attributed to the Fu-Kane model combining $Z_2$ band topology [75] and conventional spin-singlet s-wave pairing, as a robust way to produce MZM. In the current case, the band structure of $K_2Cr_3As_3$ does not exhibit an apparent $Z_2$ topology and surface Dirac cones due to the weak spin-orbital coupling [18,26,38], and other potential topologically nontrivial 3D band features in $K_2Cr_3As_3$ may not robustly support the MZM in the vortex either. Thus, the Fu-Kane mechanism is unlikely to be the primary driver here. On the other hand, $K_2Cr_3As_3$ has shown outstanding experimental signatures of spin-triplet pairing in the Knight shift measurements [16] and dominant quasi-1D band structure. It has long been theoretically proposed to host intrinsic topological pairing as a triplet $p$ wave [18,20]. This intrinsic topological pairing driven by correlation distinguishes itself with the band-topology-driven Fu-Kane scenario (Fig. 4(a)). Therefore, we thoroughly examine that whether the $p$ wave can be consistent with our key observations or not.

Firstly, the proposed $p_z$ wave pairing has a gap function $\Delta \propto \sin k_z$ on the quasi-1D Fermi surface, it exhibits a full pairing gap on the dominant quasi-1D Fermi surface aligned with our tunneling and μSR observations; it preserves time-reversal symmetry consistent with our μSR data; its triplet spin alignment is perpendicular to the chain, consistent with our observed magnetic robustness of the pairing; this pairing is also strongly supported by recent phase sensitive experiments [17]. This *p*-wave pairing in a one-dimensional system realizes a Kitaev chain in quantum materials [76]. Our theoretical analysis indicates that the observed zero-energy states in vortices are crystalline-symmetry-protected MZMs localized at domains of Kitaev chains. The relevant crystalline symmetries include two mirror reflections: one parallel ($M_{\parallel}$) and another perpendicular ($M_{\perp}$) to the CrAs chains. The mirror symmetry $M_{\parallel}$ suppresses spin-flip spin-orbit coupling along the chain direction, effectively decoupling the two spin channels into two spinless Kitaev chains. Introducing a vortex line that intersects a chain perpendicularly induces phase winding in the superconducting order parameter (Fig. 4(b)), resulting in a $0 - \pi$ phase domain wall along the central chain penetrated by the vortex line, which preserves the mirror symmetry $M_{\perp}$. This symmetry protects a pair of MZMs localized at the domain wall of each spinless Kitaev model. The wavefunctions of these MZMs extend along the vortex line (Fig. 4(c)), contributing to the observed zero-bias peak (Fig. 4(d)). The observed spin contrast of the zero-energy modes under opposite magnetic fields may arise from an additional field-induced pairing component that leads to unequal localization of opposite-spin zero modes (see Supplemental Material Fig. S17). When the vortex is centered between surface chains, the zero-energy states shift to finite energies. For a vortex centered midway between two adjacent chains, the bound states form a half-integer ladder without a zero mode, consistent with the observed trivial vortex spectra. We note that another triplet $p_x + \mathrm{i}p_y$ pairing breaks time-reversal symmetry, exhibits nodes on the quasi-1D Fermi surface, and does not feature a vortex MZM on the related *a-c* or *b*-c surface, all of which are not compatible with our data.

Moreover, the spatial distribution of the vortex bound states provides a unique quantitative fingerprint of the quasi-1D pairing physics. In quasi-2D superconductors, higher-energy CdGM states exhibit vanishing amplitude at the vortex center and are consequently absent from the vortex core. In contrast, within quasi-1D systems, all bound states maintain finite spectral weight around the core center. As demonstrated by the local density of states (LDOS) in Fig. 4(d) from our calculations, the zero-bias peak is accompanied by prominent higher-energy CdGM states at the vortex core. Our experimental data (Fig. 3(f)) aligns with this quasi-1D theoretical framework, verifying its quasi-1D electronic nature and distinguishing it from 2D topological superconductors such as Fe(Te,Se) [74]. Therefore, our observed MZM and accompanying CdGM states can support the existence of spin-triplet *p*-wave pairing.

In summary, we have overcome systematic challenges to measure the superconducting electronic structure of $K_2Cr_3As_3$, demonstrating its extraordinarily sharp full pairing gap emerging from correlated quasi-1D electrons; the applied magnetic field anomalously increases the coherence-peak energy, supporting its magnetic robustness; we detect a MZM with a chain of evidence and analyze its distinct mechanism. These advances provide systematic and high-precision electronic evidence for intrinsic topological superconductivity in $K_2Cr_3As_3$, realizing Kitaev-chain physics in quantum materials. Looking forward, our work suggests new research opportunities for this Kitaev-chain candidate. We propose to use molecular beam epitaxy to grow thin films of $K_2Cr_3As_3$ to search for zero-field MZMs at the chain boundaries. One can also fabricate $K_2Cr_3As_3$ as the STM tip, which may carry a functional MZM for exploring the braiding operation with another MZM produced from the sample. The future harnessing of the topological excitations in Kitaev-chain superconductors will advance quantum information science.

## Figures

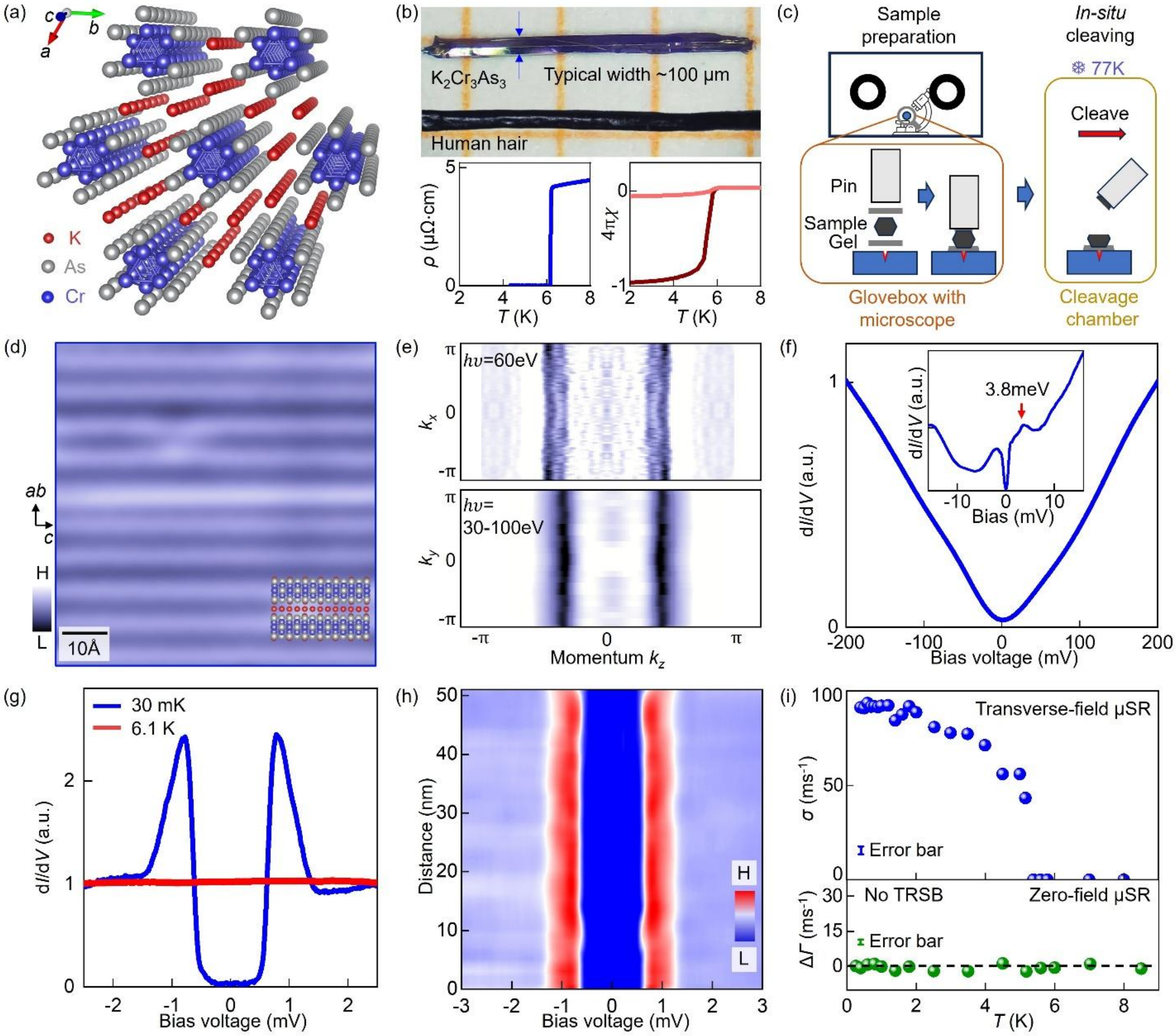

FIG. 1. Sharp pairing gap on interacting quasi-1D electrons. (a) Crystal structure of $K_2Cr_3As_3$. (b) The upper panel shows an optical image of a crystal compared with human hair; the lower left panel presents a zero resistivity transition; the lower right panel presents the field-cooled and zero-field-cooled susceptibility data, showing the diamagnetism. (c) Key procedure for preparing atomically flat surfaces for STM. Inside a glove box connected to the STM system and equipped with an optical microscope, the crystal was glued to the holder. A ceramic pin was adhered to the crystal top. This holder was transferred into the cleavage chamber to cleave the crystal *in situ*, and then transferred to STM. (d) Topographic image showing stripe-like features consistent with the crystal structure. (e) Dominant quasi-1D Fermi surface (mirror symmetrized curvature data) identified by ARPES at 10 K. (f) Tunneling spectrum over a wide energy range (lock-in modulation $V_m$ = 2 mV). The inset shows the spectrum over an intermediate range ($V_m$ = 0.3 mV), revealing a bump at 3.8 meV. (g) High-resolution spectrum ($V_m$ = 10 μV) revealing a sharp fully opened superconducting gap, which vanishes at $T_c$. (h) Spatially resolved intensity plot of the tunneling spectra. (i) The upper panel shows the transverse-field μSR relaxation rate that is proportional to the superfluid density. Its saturation behavior at low temperatures supports a fully opened pairing gap. The lower panel shows the absolute change of the electronic relaxation rate $\Delta\Gamma = \Gamma(T) - \Gamma(T > T_c)$. The error bars represent the s.d. of the fit parameters.

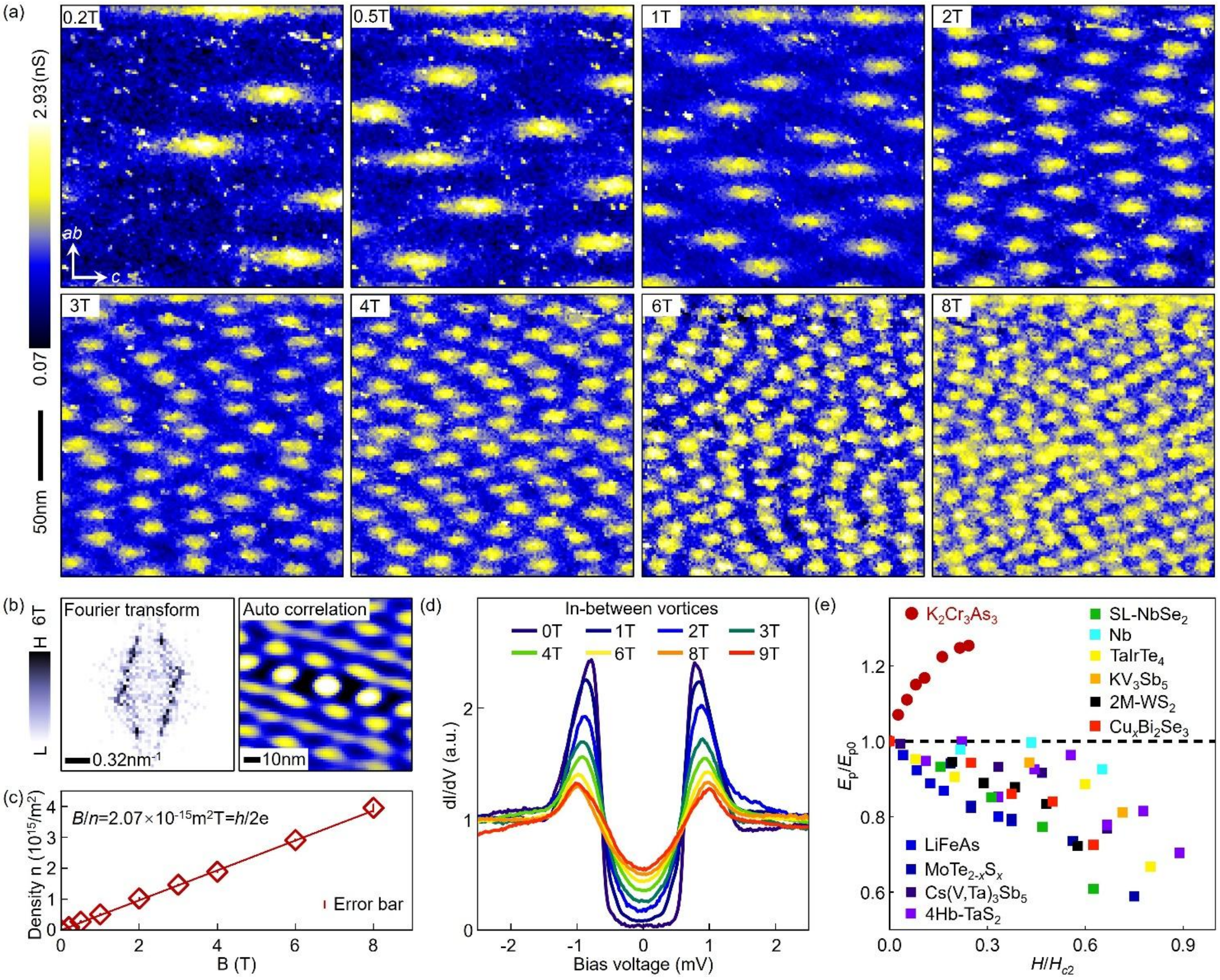

FIG. 2. Vortex lattice and anomalous coherence peak energy enhancement. (a) Zero-energy differential conductance maps acquired at the same location under various magnetic fields applied perpendicular to the crystal surface. These maps demonstrate the systematic emergence of vortices and vortex lattices. (b) Fourier transform (left panel) and autocorrelation (right panel) analysis of the vortex lattice measured at 6 T from (a), both of which reveal a distorted quasi-hexagonal lattice. (c) Vortex density plotted against magnetic field strength, based on the data in (a). The solid line represents the theoretical expectation for vortices carrying a single magnetic flux quantum ($\Phi_0 = h/2e$). (d) Differential normalized conductance spectra acquired between vortices under various magnetic fields from 0 T to 9 T. (e) Normalized coherence peak energy $E_P/E_{P0}$ as a function of magnetic field for $K_2Cr_3As_3$ and other type-II superconductor examples. The applied field is normalized by the critical field for each type-II superconductor.

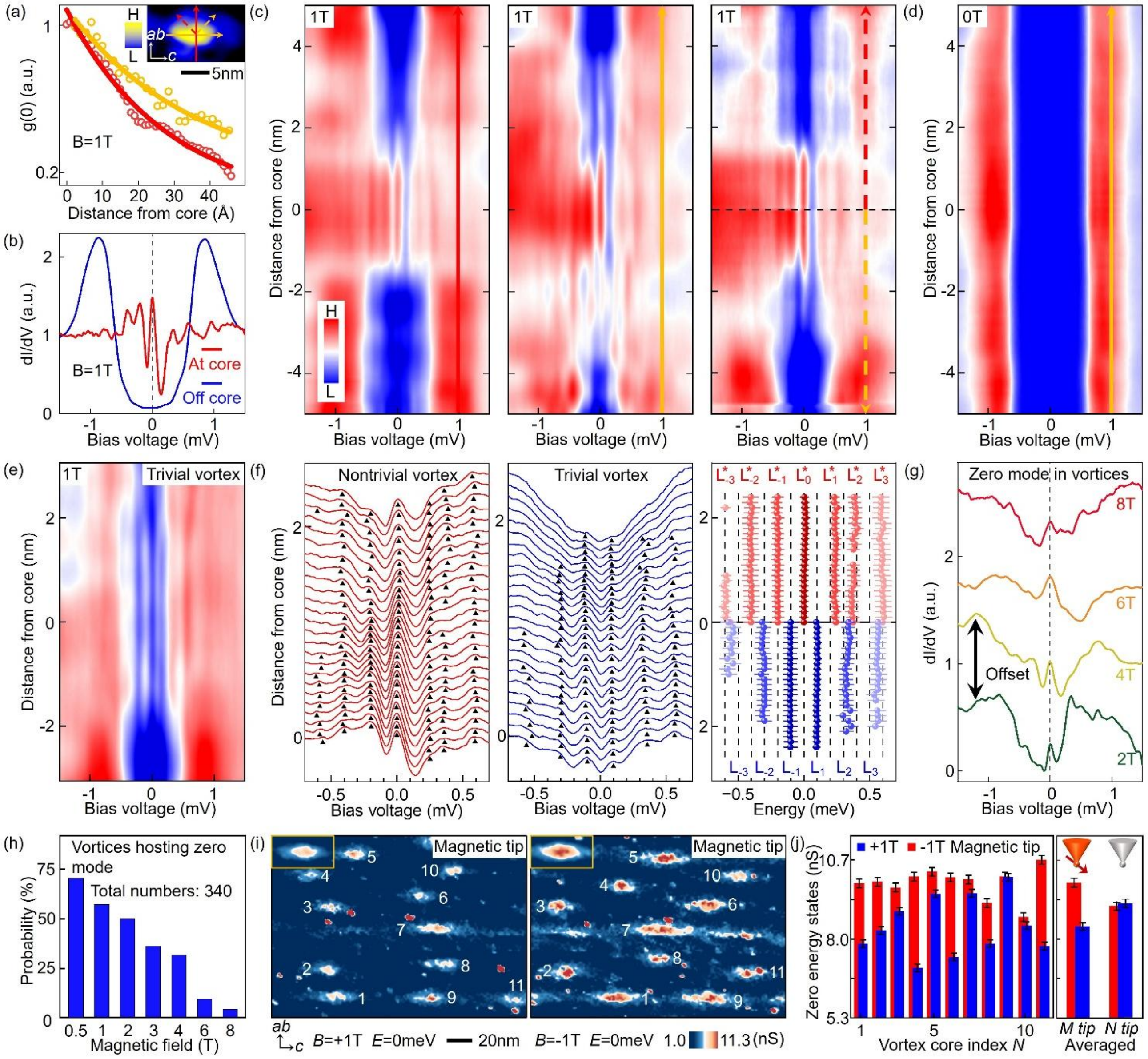

FIG. 3. MZM in vortex cores. (a) Spatial decay of vortex core states measured perpendicular and parallel to the CrAs chain direction with exponential fits (solid lines). Inset: zero-energy map of a vortex core at 1 T. (b) Observation of a sharp zero-energy bound state at the core center, accompanied by side peaks. (c) Series of differential conductance spectra acquired across the vortex core shown by the arrows in the inset of (a) exhibiting a non-splitting zero-energy peak. (d) The zero-field spectra acquired at the same location. (e) A trivial vortex core state without a zero-energy bound state taken at 1 T. (f) Waterfall plot of data from the middle panel of (c) and (e), where the triangles mark the peak positions. The right panel compares their peak positions, showing a half-integral level shift. (g) Zero-energy vortex core bound state under various magnetic fields. (h) Statistical analysis of vortices exhibiting zero mode at various magnetic fields. (i) Zero-energy map taken at $\pm 1$ T with a magnetic tip at the same location, revealing that core states at -1 T have stronger intensities. The inset shows the averaged vortex core state. (j) Left panel compares 11 pairs of nearby zero-energy core states at $\pm 1$ T with a magnetic (M) tip. The right panel shows their averaged values exhibiting a 14% difference, while such a difference diminishes to within the error bar when measuring with a nonmagnetic (N) tip.

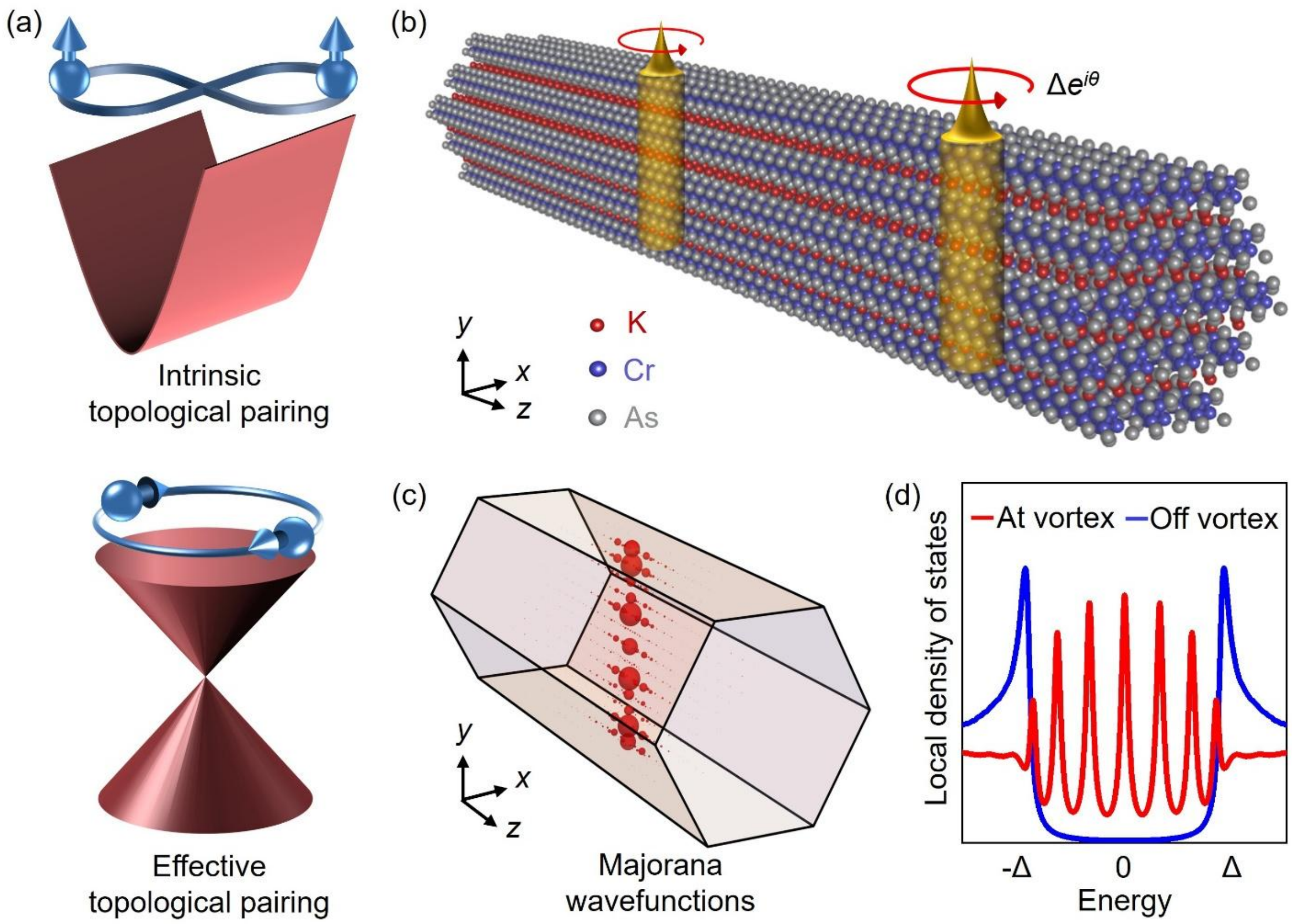

FIG. 4. Intrinsic topological pairing mechanism. (a) Comparison of intrinsic topological pairing driven by interaction and effective topological pairing driven by band topology. In the former, the correlated quasi-1D electrons form triplet $p_z$ wave pairing. In the latter, the surface Dirac electrons form helical pairing. (b) Schematic depiction of vortex flux lines oriented perpendicular to the CrAs chains. A phase winding of the superconducting order parameter $\Delta \mathrm{e}^{\mathrm{i}\theta}$ is induced around each vortex core, where $\theta$ denotes the superconducting phase. (c) Spatial distribution of the Majorana wavefunctions localized along the vortex. (d) Local density of states spectra calculated at the vortex core (red curve) and far from the vortex core (blue curve) by considering triplet $p_z$ wave pairing on a quasi-1D Fermi surface. The MZM coexists with CdGM states in the vortex core spectrum in this quasi-1D model.

## Acknowledgments

We acknowledge the support from the National Key R&D Program of China (Nos. 2023YFA1407300, 2023YFF0718403), the National Natural Science Foundation of China (Nos. 12374060, 12574151, 12447103 and 12447101), Guangdong Provincial Quantum Science Strategic Initiative (GDZX2401001). Z.G. acknowledges support from the Swiss National Science Foundation (SNSF) through SNSF Starting Grant (No. TMSGI2 211750).